\documentclass[letterpaper]{article} 
\usepackage{aaai2027}  
\usepackage[hyphens]{url}  
\usepackage{graphicx} 
\usepackage{natbib} 
\usepackage{caption} 
\usepackage{amsmath}
\usepackage{amssymb}
\usepackage{booktabs}
\usepackage{array}
\newcolumntype{L}[1]{>{\raggedright\arraybackslash}p{#1}}
\newcolumntype{C}[1]{>{\centering\arraybackslash}p{#1}}
\newcommand{\method}{PressureFM}
\newcommand{\framework}{PressureHuman}

\title{\method: A Foundation Model for Pressure-Mat Human Understanding\\with Unified Pretraining}
\author{
    Chentao Song\textsuperscript{\rm 1},
    He Zhang\corresponding\textsuperscript{\rm 1},
    Ming Yan\textsuperscript{\rm 1},
    Hongqiang Wang\textsuperscript{\rm 1},
    Yurou Yang\textsuperscript{\rm 2},
    Tao Yu\textsuperscript{\rm 1}
}
\affiliations{
    \textsuperscript{\rm 1}Beijing National Research Center for Information Science and Technology, Tsinghua University\\
    \textsuperscript{\rm 2}School of Instrumentation and Optoelectronic Engineering, Beihang University\\
    sct21@mails.tsinghua.edu.cn, \{hector\_z,ytrock\}@126.com, yami@tsinghua.edu.cn, \{wanghongqiang, zy2317213\}@buaa.edu.cn
}

\begin{document}

\maketitle

\begin{abstract}
Large-area pressure sensing enables privacy-preserving in-bed human understanding, but reusable modeling remains difficult: pressure maps are coarse, contact-limited, and support-mediated projections of 3D body states, while available datasets differ in sensor geometry, support conditions, and annotations. We introduce \textbf{\method{}} (\textbf{Pressure} \textbf{F}oundation \textbf{M}odel), a foundation model for in-bed pressure sensing, pretrained from scratch on 1.0M records from eight public pressure datasets. Its compact global-spatial encoder combines a regular lattice with Pressure-Guided Sparse Support Fusion (PSSF), preserving local load and boundary cues without tokenizing every taxel. Pressure-specific self-supervision and annotation-routed supervision allow each dataset to contribute only compatible objectives, enabling joint pretraining across incompatible label spaces. We instantiate \method{} in \textbf{\framework{}}, a unified pressure-to-human system that combines pressure-native canonicalization with task-specific interfaces for posture classification, body-part segmentation, and human mesh recovery (HMR). We further construct an independent synchronized in-bed pressure-motion-capture benchmark that varies mattress firmness through controlled air pressure while keeping the sensing setup fixed. Across target-supervised evaluation and cross-benchmark transfer, \framework{} achieves competitive or state-of-the-art performance across posture classification, body-part segmentation, and HMR, while also transferring effectively to unseen-task waist circumference regression.
\end{abstract}

\begin{links}
    \link{Project Page}{https://metaverse-ai-lab-thu.github.io/PressureFM/}
\end{links}

\section{Introduction}
Large-area pressure sensing provides a distinctive modality for privacy-preserving in-bed human understanding. Unlike cameras, pressure arrays do not capture identifiable appearance and remain effective in darkness, under bedding, and under severe visual occlusion. By measuring body-support interaction, they directly capture how the body contacts and loads the supporting surface. More broadly, large-area contact-force fields offer a complementary physical-interaction modality for Physical AI and multimodal human understanding, capturing embodied load dynamics that vision alone cannot observe. These properties have enabled applications ranging from lying-posture recognition and contact analysis to in-bed pose estimation and human mesh recovery
\citep{grimm2011automatic,clever2020bodies,lee2021configurablebed,liu2023slp,ye2024jointpressure,xie2024pimesh,wu2025pihmr}.

\begin{figure}[t]
\centering
\includegraphics[width=\columnwidth]{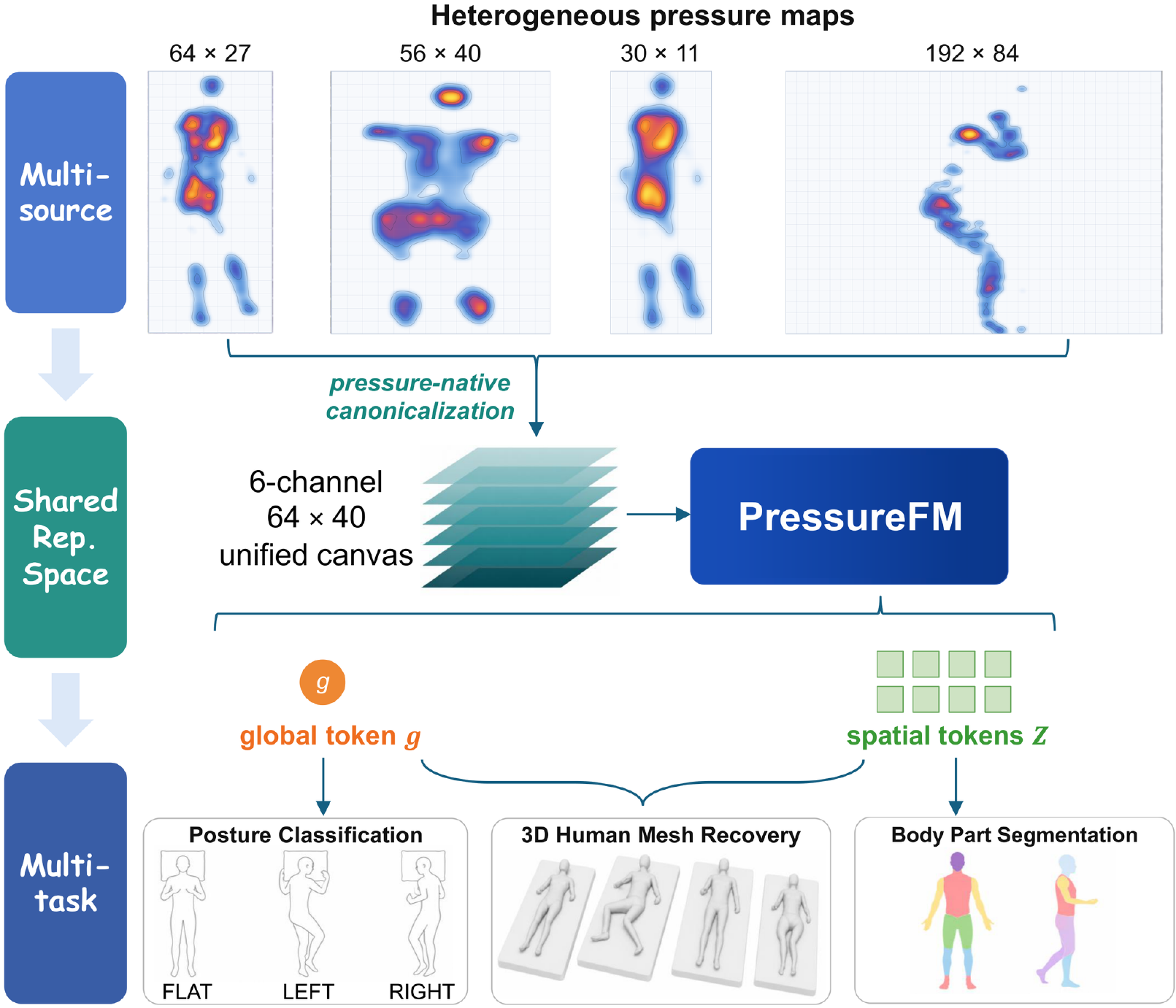}
\caption{\method{} learns transferable global and spatial pressure representations. \framework{} combines sensor canonicalization, \method{}, and task interfaces for classification, segmentation, and 3D body recovery.}
\label{fig:teaser}
\end{figure}

Despite this progress, existing pressure-based systems remain fragmented across sensors, datasets, and tasks. Most methods are designed for a particular sensing surface and a single downstream task. Available datasets vary substantially in sensor geometry, calibration, support conditions, and annotation granularity, which ranges from posture classes and contact regions to joints and parametric body models. Nevertheless, they capture complementary aspects of the same underlying body-support interactions. As foundation models increasingly unify heterogeneous visual, tactile, and physical modalities, this raises a central question: can we learn a reusable pressure representation from heterogeneous datasets without requiring a shared sensor configuration or label space?

The pressure map is a coarse, contact-limited, and support-mediated projection of a 3D body state. Its low spatial resolution obscures fine anatomical structure, while non-contacting body parts leave little or no evidence. This projection is inherently ambiguous, as different poses and body shapes may produce similar contact patterns. Meanwhile, sensor calibration, array geometry, and support compliance can produce different observations for similar body configurations. A reusable representation must therefore preserve scarce local evidence, reason globally under ambiguity, and remain selectively invariant to acquisition-specific variation.

While sensor heterogeneity determines the invariances the representation must learn, task heterogeneity determines the information it must retain. Posture classification, body-part segmentation, and human mesh recovery probe complementary levels of the same underlying body-support interaction—from global semantics to dense spatial structure and metric geometry—providing complementary supervision for a shared global-spatial representation paired with output-specific interfaces. Beyond these closely related tasks, a reusable representation should support downstream objectives that are not directly supervised during pretraining.

Motivated by this observation, we introduce \method{}, an in-bed pressure foundation model for heterogeneous large-area pressure data. From a canonical pressure field preserving load, valid support, and spatial structure across native arrays, \method{} combines a compact lattice with Pressure-Guided Sparse Support Fusion (PSSF) to retain high-resolution load and boundary cues without tokenizing every taxel. Pretrained from scratch on 1.0M non-test records from eight public datasets via pressure self-supervision and annotation-routed task losses, \method{} is instantiated in \framework{} with task interfaces for posture classification, body-part segmentation, HMR, and unseen-task waist circumference regression. We also construct a held-out synchronized pressure-MoCap benchmark varying mattress firmness via internal air pressure under a fixed sensor.

Our contributions are:
\begin{itemize}
\item \textbf{\method{}}: an in-bed pressure foundation model for large-area pressure sensing combining a compact spatial lattice, PSSF, and annotation-routed multi-source pretraining on 1.0M records from eight public datasets.
\item \textbf{\framework{}}: a unified pressure-to-human system integrating pressure-native canonicalization, \method{}, and task-specific interfaces, achieving strong performance across posture classification, body-part segmentation, HMR, and unseen-task waist regression.
\item \textbf{Controlled-support benchmark}: an independent held-out synchronized in-bed pressure-MoCap benchmark varying inflatable-mattress firmness to evaluate generalization under changing support conditions.
\end{itemize}

\section{Related Work}

\paragraph{Pressure sensing and in-bed datasets.}
Pressure-sensing mattresses support privacy-preserving posture estimation and patient monitoring \citep{grimm2011automatic,casas2019pressurepose,lee2021configurablebed,pouyan2017pmd}.
Public datasets span sensor layouts and supervision: PressurePose and SLP support HMR, Smart-Bedsheet and HLPPDat (HLPP) posture recognition, and PoPu body-part segmentation \citep{clever2020bodies,liu2023slp,guo2022lwtool,husak2025hlppdat,fonseca2023popu}.
Their calibration, taxel geometry, support conditions, and labels differ; resolution and split design further affect generalization \citep{xie2025wheretoimprove}.
Most pipelines optimize one source and task \citep{liu2019seeingundercover,davoodnia2022posepressure,davoodnia2023pressuremasked}, leaving multi-source representation learning open.

\paragraph{In-bed body recovery.}
PressureNet \citep{clever2020bodies} introduced pressure-to-SMPL \citep{loper2015smpl} recovery from synthetic bed-pressure supervision. Subsequent methods \citep{clever2023bodypressure,ye2024jointpressure,xie2024pimesh,wu2025pihmr} have explored in-bed human reconstruction by incorporating body geometry, contact information, temporal modeling, or multimodal supervision. Despite these advances, existing methods primarily focus on task-specific reconstruction under particular sensing configurations. In contrast, we learn a shared pressure representation across heterogeneous datasets while retaining specialized HMR interfaces.

\paragraph{Transferable pressure representations.}
Masked modeling and teacher-student learning produce transferable visual features \citep{he2022mae,caron2021dino,oquab2023dinov2}, and tactile foundation models extend this across optical sensors \citep{higuera2024sparsh,yang2024unitouch,gupta2025sitr,yang2025anytouch}. Large-area pressure instead forms a sparse, support-mediated load field whose zeros, invalid regions, and force ordering carry physical meaning, while varying arrays and incompatible labels violate calibrated-grid assumptions in partial-supervision methods \citep{bachmann2022multimae,baevski2022data2vec}. Our multi-source pretraining framework learns a shared global-spatial representation via PSSF and annotation routing, evaluated across target-supervised tasks, source-only transfer, low-label adaptation, unseen-task reuse, and gain stability.

\begin{figure*}[!t]
\centering
\includegraphics[width=0.98\textwidth]{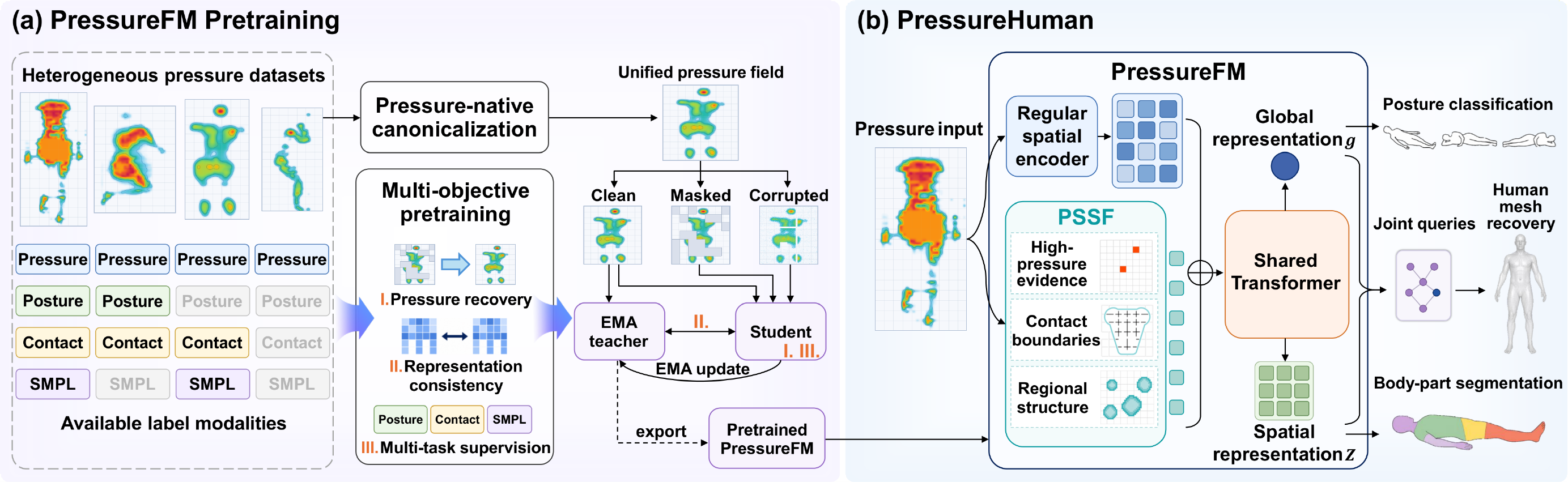}
\caption{Overview of \method{} pretraining and its downstream instantiation in \framework{}.
(a) Heterogeneous native arrays are mapped to a shared pressure field and jointly pretrain \method{} through pressure recovery,
representation consistency, and annotation-routed supervision.
(b) \framework{} reuses the pretrained global and spatial
representations through task-specific interfaces for classification,
segmentation, and HMR.}
\label{fig:method}
\end{figure*}
\section{Method}
Large-area pressure arrays differ in geometry, amplitude response, and valid support; informative load peaks and contact boundaries are spatially non-uniform; and public datasets carry incompatible annotations. These properties motivate pressure-native canonicalization, a global-spatial encoder with sparse high-resolution support, and annotation-routed multi-source pretraining (Fig.~\ref{fig:method}). Pressure-native canonicalization acts as the shared input adapter during pretraining and inference; \method{} is the pretrained global-spatial encoder, while \framework{} couples it with canonicalization and task-specific interfaces.

\subsection{Pressure-Native Canonicalization}
For native pressure $P$ and valid-taxel mask $M$, \framework{} constructs a six-channel canonical field:
\begin{equation}
X=C(P,M)=\left[q,\operatorname{rank}(q),\ell,M,x,y\right]
\in\mathbb{R}^{6\times64\times40}.
\label{eq:input}
\end{equation}
Here $q$, $\operatorname{rank}(q)$, $\ell$, and $(x,y)$ denote robust load, positive-taxel rank, local contrast, and normalized support coordinates.
Specifically, $q$ applies valid-mask quantile normalization between the $1\%$ and $99\%$ empirical quantiles ($Q_{0.01}, Q_{0.99}$) clipped to $[0,1]$, $\ell$ computes $7\times7$ masked local contrast on raw pressure via $\frac{1}{2}(\tanh((P-\mu)/\sqrt{\sigma^2+\epsilon})+1)$, and after bilinear resampling to $64\times40$ (nearest-neighbor for $M$), $\operatorname{rank}(q)$ recomputes the right-rank empirical CDF over positive valid taxels while keeping zero and invalid taxels at zero.
Together with $M$ and fixed linear grids $(x,y)\in[-1,1]^2$, these channels preserve load order and contact structure while separating missing support from zero load, without exposing dataset or sensor identity.
Every source is transformed directly from its native array to this field without intermediate sensor canvases or random flips that violate bed laterality (full equations in the supplement).
\subsection{Global-Spatial \method{} Encoder}
Overall contact extent requires full-field coverage, whereas informative cues concentrate at load peaks and contact boundaries. Uniform downsampling blurs these cues, while full self-attention over all $64\times40$ taxels wastes computation on empty regions. We therefore pair a regular lattice with Pressure-Guided Sparse Support Fusion (PSSF), which scores valid locations, augments selected supports with learned regional summaries, and supplies this evidence to lattice tokens through gated cross-attention.

The fused lattice and a learned global token are contextualized by a shared Transformer:
\begin{equation}
(g,Z)=f_\theta(X),\qquad
g\in\mathbb{R}^{384},\quad
Z\in\mathbb{R}^{384\times16\times10}.
\label{eq:encoder}
\end{equation}
Here $g$ summarizes body-level configuration and $Z$ preserves spatial contact geometry. The convolutional frontend downsamples the canonical field by $4\times$ to a $16\times10$ lattice of width 384. In parallel, PSSF scores every valid taxel by a weighted combination of normalized load and local boundary magnitude ($s_i=1.5\bar q_i+0.75b_i$), selects the top 96 high-salience supports alongside 12 pressure-biased learned regional summaries, and injects these 108 tokens into the regular lattice through gated 12-head cross-attention. A 12-block Transformer (width 384, 12 heads, MLP ratio 3) then jointly contextualizes the 160 lattice tokens and one global token. The reusable encoder contains 28.2M parameters, increasing to 38.8M with pretraining-specific heads, which are discarded during downstream deployment. Further details are provided in the supplementary material.

\subsection{Annotation-Routed Multi-Source Pretraining}
Every dataset supplies a pressure field, while only subsets supply posture, contact, joint, or SMPL labels. Rather than discarding supervision or imputing missing targets, we combine universal pressure self-supervision with annotation-routed task losses activated only where labels exist. The student processes clean, masked, and physically corrupted views while an EMA teacher encodes the clean view:
\begin{align}
\mathcal{L}={}&
\lambda_{\rm rec}\mathcal{L}_{\rm rec}
+\lambda_{\rm cor}\mathcal{L}_{\rm cor}
+\lambda_{\rm con}\mathcal{L}_{\rm con}\notag\\
&+\lambda_{\rm reg}\mathcal{L}_{\rm reg}
+\lambda_{\rm sem}\mathcal{L}_{\rm sem}
+\mathcal{L}_{\rm route}.
\label{eq:objective}
\end{align}
Here, $\mathcal{L}_{\rm rec}$ and $\mathcal{L}_{\rm cor}$ reconstruct clean, masked, and physically corrupted pressure fields to preserve load distribution and contact boundaries; $\mathcal{L}_{\rm con}$ and $\mathcal{L}_{\rm reg}$ align student global and spatial features with the EMA teacher while preventing representation collapse via variance--covariance regularization; $\mathcal{L}_{\rm sem}$ enforces semantic alignment where compatible posture labels exist; and $\mathcal{L}_{\rm route}$ activates contact and SMPL/joint losses strictly on records carrying those annotations (Tab.~\ref{tab:corpus}). Because every loss term is intersected with per-source weights and per-sample label availability, datasets with disjoint label spaces contribute complementary supervision without requiring label imputation (exact loss weights and schedules are detailed in the supplement).

\subsection{\framework{} and Task Interfaces}
\begin{table*}[t]
\centering
\small
\setlength{\tabcolsep}{3pt}

\begin{tabular*}{\textwidth}{@{\extracolsep{\fill}}llrrrc@{}}
\toprule
Source & Native grid & Stage-A records & Stage-B draws & Stage-B (\%) & \shortstack{Routed weights\\posture/contact/HMR} \\
\midrule
BodyPressureSD & 64$\times$27 & 97495 & 72000 & 15.0 & 0.5/1/0.85 \\
Configurable Bed & 64$\times$27 & 61368 & 19200 & 4.0 & --/1/-- \\
PressurePose & 64$\times$27 & 184000 & 105600 & 22.0 & 1/1/1 \\
Smart-Bedsheet train/val & 56$\times$40 & 418814 & 12000 & 2.5 & 1$^{\dagger}$/1/-- \\
TIP train/validation & 56$\times$40 & 124043 & 192000 & 40.0 & --/1/1 \\
SLP subjects 1--80 excl.\ 7 & 192$\times$84 & 10665 & 38400 & 8.0 & --/1/0.85 \\
PMD (I + II) & 32$\times$64 & 20489 & 7680 & 1.6 & --/--/-- \\
PoPu non-test (occ.\ + empty) & 64$\times$27 & 85000 & 33120 & 6.9 & 0.5/1/-- \\
\bottomrule
\end{tabular*}

\caption{Release-parent composition, grids, sampling, and routed weights (Stage A: 1001874 records, 8 datasets; Stage B: 480000 draws; self-supervision weight 1 throughout; $^{\dagger}$shared 4-class lying ontology; intersected with per-record label availability). Evaluation-only datasets (HLPPDat 30$\times$11, 1280; ours 62$\times$26, 43000) and split details are in the supplement.}
\label{tab:corpus}
\end{table*}

Because posture classification, body-part segmentation, and HMR query body-support evidence at different granularities, we keep \method{} decoder-agnostic and attach output-specific interfaces to $(g,Z)$:
\begin{equation}
(g,Z)=f_\theta\!\left(C(P,M)\right),\qquad
\hat{y}_t=h_{\phi_t}(g,Z,a_t),
\label{eq:p2h}
\end{equation}
where $C$ is canonicalization and $h_{\phi_t}$ is the task interface. TIP uses no auxiliary input ($a_t=\varnothing$); on SLP and PressurePose, the network reads pressure only while gender selects the SMPL body model for geometry decoding, losses, and evaluation. Posture classification reads $(g,Z)$ with a pressure-geometric summary; segmentation decodes $Z$ into dense body-part labels; HMR combines $g$ and $Z$ in an iterative SMPL refiner where rotation-conditioned joint queries attend to localized spatial evidence (see supplement).

\section{Datasets and Evaluation Protocols}

\paragraph{Corpora and supervision.}
Whereas prior in-bed HMR systems train on 90K--184K frames from one or two sources (PressurePose, SLP/BodyPressureSD, or TIP; full literature comparison in the supplement), \method{} pretrains on 1.0M records spanning eight public datasets (Tab.~\ref{tab:corpus}), while HLPPDat and our controlled-support benchmark remain strictly evaluation-only. Downstream evaluations follow published splits where available (PressurePose, SLP, HLPP, TIP) and fixed subject-level splits on PoPu (40/10/10) and Smart-Bedsheet (9/2/2; details in supplement). Because BodyPressureSD reuses SLP 3D poses and Configurable Bed contains duplicate frames in its public release, corpus sizes denote total training records rather than unique physical captures, with test exclusions on within-dataset subject IDs.

\paragraph{Pretraining and data access.}
Pretraining consists of a one-pass Stage A over the full pool followed by 20K quality-weighted Stage-B updates with AdamW (batch size 24; sampling proportions in Tab.~\ref{tab:corpus}). Self-supervised pressure recovery runs across all sources, whereas task losses route only to compatible annotations (excluding PoPu polygons and PMD postures from pretraining; optimizer and schedule details are in the supplement). Crucially, each experimental regime binds to a strict data-access contract: source-only transfer excludes the entire target dataset (records, labels, and normalization statistics) prior to pretraining, while target-supervised adaptation uses only target train/validation splits with test subjects held out. Input/initialization controls share a TIP-excluded parent pool, and architecture controls share the release pool.

\paragraph{Evaluation regimes.}
We evaluate target-supervised learning, source-only cross-benchmark transfer, backbone replacement in PressureNet and BodyMAP, low-label adaptation, and unseen-task waist regression, with model selection based on development splits.

\paragraph{Controlled-support benchmark.}
We collect 43K pressure frames (120 sequences, six participants) on a fixed $62\times26$ piezoresistive mat ($1.86\times0.78$\,m) synchronized with motion-capture SMPL ground truth across three internal mattress air pressures ($\approx$2, 10, and 15\,kPa) that vary support firmness without altering sensor calibration. Excluded from all training and selection, evaluation uses the common 35.7K paired frames (acquisition details in the supplement).

\section{Experiments}

\subsection{Setup and Target-Supervised Tasks}
PressurePose errors are in cm; other geometric errors are in mm; ACC-ERR is in mm/frame$^2$; classification, segmentation, and PCK are percentages.

\begin{table*}[!t]
\centering
\small
\setlength{\tabcolsep}{1.0pt}
\newcommand{\phFour}[4]{%
\multicolumn{12}{@{}c@{}}{\begin{tabular}{@{}*{4}{C{0.1275\linewidth}}@{}}
#1 & #2 & #3 & #4
\end{tabular}}}
\newcommand{\phTwo}[2]{%
\multicolumn{12}{@{}c@{}}{\begin{tabular}{@{}*{2}{C{0.255\linewidth}}@{}}
#1 & #2
\end{tabular}}}
\begin{tabular}{@{}L{0.44\linewidth}*{12}{C{0.041\linewidth}}@{}}
\toprule
\textbf{Method} & \multicolumn{12}{c}{\textbf{Results}} \\
\midrule
\multicolumn{1}{@{}l}{\textit{PressurePose (single frame)}} &
\multicolumn{12}{@{}c@{}}{\begin{tabular}{@{}*{3}{C{0.17\linewidth}}@{}}
MPJPE $\downarrow$ & v2v $\downarrow$ & 3DVPE $\downarrow$
\end{tabular}} \\
PressureNet \citep{clever2020bodies} &
\multicolumn{12}{@{}c@{}}{\begin{tabular}{@{}*{3}{C{0.17\linewidth}}@{}}
11.18 & 13.50 & 3.94
\end{tabular}} \\
PressureNet + \method{} (frozen) &
\multicolumn{12}{@{}c@{}}{\begin{tabular}{@{}*{3}{C{0.17\linewidth}}@{}}9.28 & 11.30 & 3.48\end{tabular}} \\
PressureNet + \method{} (fine-tuned) &
\multicolumn{12}{@{}c@{}}{\begin{tabular}{@{}*{3}{C{0.17\linewidth}}@{}}8.22 & 10.00 & 3.12\end{tabular}} \\
\textbf{\framework} &
\multicolumn{12}{@{}c@{}}{\begin{tabular}{@{}*{3}{C{0.17\linewidth}}@{}}
\textbf{7.36} & \textbf{8.85} & \textbf{2.83}
\end{tabular}} \\
\midrule
\multicolumn{1}{@{}l}{\textit{SLP (single frame)}} &
\phTwo{MPJPE $\downarrow$}{PVE $\downarrow$} \\
BodyMAP (Conv, PI) \citep{ye2024jointpressure} & \phTwo{76.4}{93.2} \\
BodyMAP + \method{} (frozen) & \phTwo{104.7}{124.2} \\
BodyMAP + \method{} (fine-tuned) & \phTwo{76.1}{92.5} \\
\textbf{\framework{}} & \phTwo{\textbf{74.5}}{\textbf{91.2}} \\
\midrule
\multicolumn{1}{@{}l}{\textit{TIP (single frame)}} &
\phFour{MPJPE $\downarrow$}{PA-MPJPE $\downarrow$}{MPVE $\downarrow$}{ACC-ERR $\downarrow$} \\
HMR-KD \citep{wu2025pihmr} & \phFour{66.30}{52.41}{83.01}{24.41} \\
BodyMap-WS \citep{wu2025pihmr} & \phFour{71.48}{\textbf{40.91}}{80.08}{27.98} \\
PI-HMR \citep{wu2025pihmr} & \phFour{62.01}{--}{--}{--} \\
\textbf{\framework{}} & \phFour{\textbf{54.11}}{42.17}{\textbf{64.05}}{\textbf{22.84}} \\
\midrule
\multicolumn{1}{@{}l}{\textit{TIP (temporal)}} &
\phFour{MPJPE $\downarrow$}{PA-MPJPE $\downarrow$}{MPVE $\downarrow$}{ACC-ERR $\downarrow$} \\
TCMR \citep{choi2021tcmr,wu2025pihmr} & \phFour{64.37}{46.76}{74.66}{20.12} \\
PIMesh \citep{xie2024pimesh,wu2025pihmr} & \phFour{76.47}{54.65}{90.54}{21.86} \\
PI-HMR \citep{wu2025pihmr} & \phFour{59.46}{44.53}{69.92}{9.12} \\
PI-HMR + KD + TTO \citep{wu2025pihmr} & \phFour{55.50}{41.81}{65.15}{9.96} \\
\textbf{\framework{}} & \phFour{\textbf{51.64}}{\textbf{39.29}}{\textbf{61.22}}{\textbf{8.97}} \\
\bottomrule
\end{tabular}
\caption{Target-supervised HMR and backbone replacement (cm on PressurePose, mm on SLP/TIP, mm/frame$^2$ for ACC-ERR). Host + \method{} replaces only the encoder under each host's protocol (frozen: head only; fine-tuned: upper 4 blocks on PressureNet, full encoder on BodyMAP). Temporal \framework{} uses 15 frames; baselines keep published protocols.}
\label{tab:supervised-hmr}
\end{table*}

\begin{table}[!tb]
\centering
\small
\setlength{\tabcolsep}{1.5pt}
\begin{tabular*}{\columnwidth}{@{\extracolsep{\fill}}lrrrr@{}}
\toprule
& \multicolumn{2}{c}{Release run} & \multicolumn{2}{c}{3-seed mean$\pm$SD} \\
\cmidrule(lr){2-3}\cmidrule(l){4-5}
Method & Acc. & F1 & Acc. & F1 \\
\midrule
\multicolumn{5}{@{}l}{\textit{HLPP classification (20-subject LOSO)}} \\
HOG+KNN & 99.5 & -- & -- & -- \\
CNN (2-conv) & 97.6 & -- & -- & -- \\
\textbf{\framework{}} & \textbf{99.8} & -- & 99.69$\pm$0.14 & 99.69$\pm$0.13 \\
\midrule
\multicolumn{5}{@{}l}{\textit{PoPu body-part segmentation}} \\
Method & mIoU & Dice & mIoU & Dice \\
U-Net & 55.6 & 70.6 & \textbf{56.12$\pm$0.45} & \textbf{71.05$\pm$0.40} \\
DeepLabV3+ & 53.7 & 68.8 & 53.50$\pm$0.20 & 68.64$\pm$0.17 \\
\textbf{\framework{}} & \textbf{55.9} & \textbf{70.8} & 55.56$\pm$0.29 & 70.51$\pm$0.27 \\
\bottomrule
\end{tabular*}
\caption{Target-supervised classification and segmentation (\%, $\uparrow$). HLPP baselines from \citet{husak2025hlppdat} (fixed HOG Acc.\ 99.453\%); local PoPu models share splits, inputs, and evaluator. Fixed pretrained checkpoint; HLPP seeds 41--43, PoPu seeds 42--44.}
\label{tab:recognition}
\end{table}

Tabs.~\ref{tab:supervised-hmr} and~\ref{tab:recognition} compare target-supervised specialists. Published HMR and HLPP baselines retain their reported protocols, while local U-Net and DeepLabV3+ share identical PoPu splits, inputs, and evaluation with \framework{}. Both TIP and PoPu specialists start from target-excluded parents, and HLPP uses 20-subject LOSO with readouts and statistics fit strictly on the 19 training subjects. On HMR, single-frame \framework{} outperforms prior baselines across PressurePose, SLP, and TIP MPJPE/MPVE/ACC-ERR (trailing BodyMap-WS only on TIP PA-MPJPE), while adding a 15-frame temporal interface surpasses all baselines across every TIP metric without test-time optimization, while maintaining real-time inference on an RTX3090 (23.5\,ms single-frame; 27.1\,ms per 15-frame window).

\paragraph{Repeatability of classification and segmentation.}
Starting from the same pretrained checkpoint (Tab.~\ref{tab:recognition}; frozen on HLPP, co-adapted on PoPu), multi-seed repeats confirm low variance: \framework{} consistently exceeds the HLPP baselines and matches a dedicated U-Net while outperforming DeepLabV3+ on PoPu under the same local protocol, showing one shared backbone supports both global classification and dense parsing.

\begin{figure}[t]
\centering
\includegraphics[width=0.95\columnwidth]{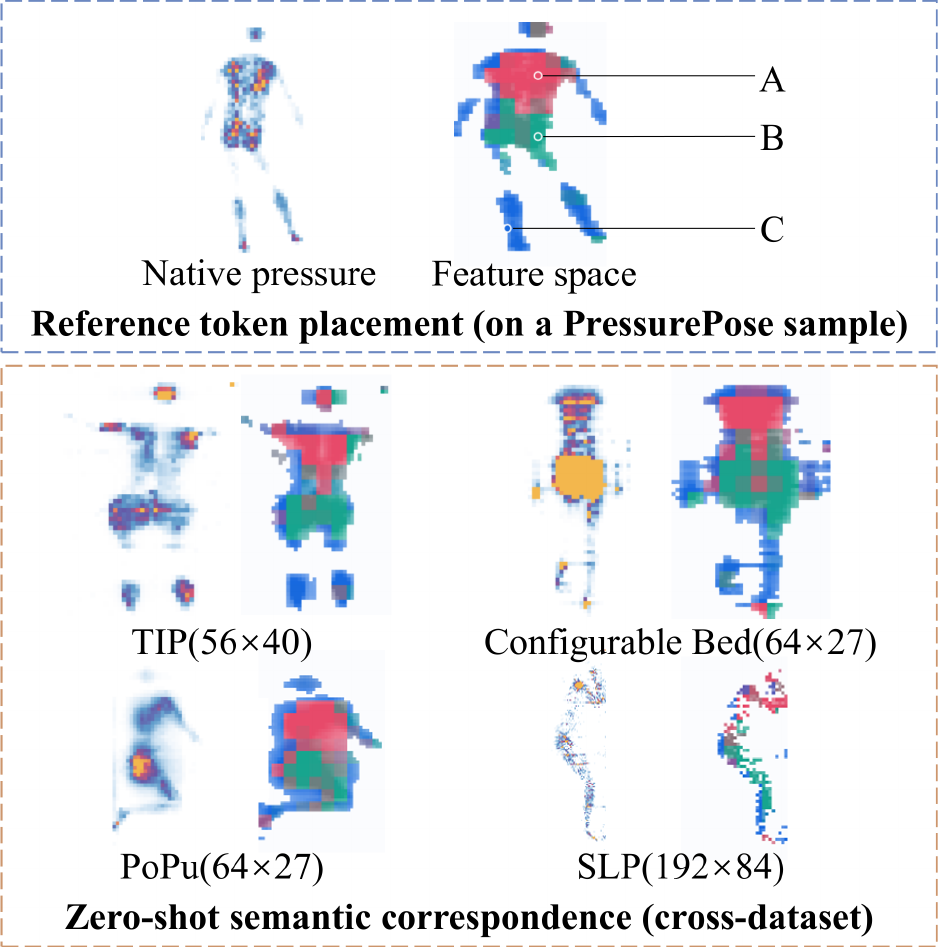}
\caption{Cross-dataset feature similarity. Cosine similarity to fixed PressurePose reference tokens highlights recurring contact-supported regions across sensors. Spatial position can also influence the similarities.}
\label{fig:feature-correspondence}
\end{figure}

\subsection{Generalization across Support Conditions}
Tab.~\ref{tab:controlled} evaluates zero-shot transfer to our held-out controlled-support benchmark on identical paired frames while preserving each baseline's native temporal window. Despite operating on single frames, \framework{} outperforms both single-frame PressureNet and 16-frame PIMesh across every pooled geometric, temporal-smoothness, and keypoint-accuracy metric. More importantly, the advantage holds consistently across all three mattress firmness levels (soft, medium, and firm): as support compliance changes, contact area and pressure gradients shift substantially, yet \framework{} achieves the lowest PA-MPJPE in 17 of 18 participant-by-firmness cells (full breakdown in the supplement). This demonstrates that multi-source pressure canonicalization and pretraining decouple body-pose inference from fixed mattress mechanics.

\begin{table*}[!tb]
\centering
\small
\setlength{\tabcolsep}{2.5pt}
\begin{minipage}[t]{0.55\textwidth}
\centering
\textbf{(a) Pooled performance (35739 paired frames)}\\[2pt]
\begin{tabular*}{\linewidth}{@{\extracolsep{\fill}}lcrrrr@{}}
\toprule
Method & $T$ & PA-MPJPE & ACC-ERR & PA-MPVE & PCK \\
\midrule
PressNet & 1 & 173.95 & 66.01 & 215.26 & 57.08 \\
PIMesh & 16 & 171.35 & 23.55 & 200.80 & 55.76 \\
\textbf{Ours} & 1 & \textbf{145.84$\pm$0.96} & \textbf{22.09$\pm$0.64} & \textbf{176.28$\pm$1.46} & \textbf{66.71$\pm$0.38} \\
\bottomrule
\end{tabular*}
\end{minipage}\hfill
\begin{minipage}[t]{0.42\textwidth}
\centering
\textbf{(b) Firmness-stratified PA-MPJPE (mm) $\downarrow$}\\[2pt]
\begin{tabular*}{\linewidth}{@{\extracolsep{\fill}}lrrr@{}}
\toprule
Method & $\approx$2\,kPa & $\approx$10\,kPa & $\approx$15\,kPa \\
\midrule
PressNet & 175.79 & 171.38 & 175.32 \\
PIMesh & 173.84 & 169.86 & 169.22 \\
\textbf{Ours} & \textbf{151.53$\pm$1.02} & \textbf{142.40$\pm$1.14} & \textbf{141.05$\pm$0.77} \\
\bottomrule
\end{tabular*}
\end{minipage}
\caption{Held-out controlled-support benchmark (6 subjects, 120 sequences, 35739 paired frames). Ours (\framework{}) reports mean$\pm$SD over 10 runs (41--50); PIMesh \citep{xie2024pimesh} and PressureNet (PressNet) \citep{clever2020bodies} are fixed runs. Errors in mm ($\downarrow$), ACC-ERR in mm/frame$^2$ ($\downarrow$), PCK = PA-PCK@150 (\%, $\uparrow$). Full 6$\times$3 matrix (ours lowest in 17/18 cells, 126.01--174.13\,mm) in supplement.}
\label{tab:controlled}
\end{table*}

\subsection{Source-Only Cross-Benchmark Transfer}
Tab.~\ref{tab:frozen} tests transfer using target-excluded parents (zero target records, labels, or statistics in pretraining or selection; per-endpoint parent lineage in the supplement) against local single-source baselines evaluated on identical target tests.
\begin{table}[!tb]
\centering
\small
\setlength{\tabcolsep}{1.5pt}
\begin{tabular*}{\columnwidth}{@{\extracolsep{\fill}}lrrrrrr@{}}
\toprule
& \multicolumn{3}{c}{\textbf{Source held-out}} & \multicolumn{3}{c}{\textbf{Target test}} \\
\cmidrule(lr){2-4}\cmidrule(l){5-7}
\multicolumn{7}{@{}l}{\textit{HMR: PressurePose $\rightarrow$ TIP (rMPJPE / PA / rMPVE, mm $\downarrow$)}} \\
PressNet & 137.8 & 125.1 & 166.3 & 174.7 & 148.8 & 233.4 \\
\textbf{\framework{}} & \textbf{120.9} & \textbf{106.5} & \textbf{144.4} & \textbf{155.2} & \textbf{128.4} & \textbf{191.3} \\
\midrule
\multicolumn{7}{@{}l}{\textit{Posture: Smart-Bedsheet $\rightarrow$ HLPP (Acc.\ / F1, \% $\uparrow$)}} \\
HOG+KNN & \multicolumn{2}{r}{89.6} & 88.0 & \multicolumn{2}{r}{26.3} & 25.3 \\
SimpleCNN & \multicolumn{2}{r}{92.5} & 91.1 & \multicolumn{2}{r}{24.0} & 12.3 \\
\textbf{\framework{}} & \multicolumn{2}{r}{\textbf{98.7}} & \textbf{98.3} & \multicolumn{2}{r}{\textbf{54.4}} & \textbf{46.4} \\
\midrule
\multicolumn{7}{@{}l}{\textit{Seg.: projected masks $\rightarrow$ PoPu (mIoU / Dice, \% $\uparrow$)}} \\
U-Net & \multicolumn{2}{r}{59.0} & 73.1 & \multicolumn{2}{r}{10.6} & 17.9 \\
DeepLabV3+ & \multicolumn{2}{r}{48.7} & 64.0 & \multicolumn{2}{r}{13.8} & 22.1 \\
\textbf{\framework{}} & \multicolumn{2}{r}{\textbf{60.6}} & \textbf{74.2} & \multicolumn{2}{r}{\textbf{22.0}} & \textbf{34.4} \\
\bottomrule
\end{tabular*}
\caption{Source-only transfer (target excluded from pretraining/selection; HLPP uses 0-update posture head from target-excluded parent; lineage in supplement). PA = PA-MPJPE; PressNet = PressureNet.}
\label{tab:frozen}
\end{table}

\framework{} improves all target metrics across HMR, posture classification, and segmentation under sensor-layout and projected-to-real mask shifts, motivating low-label adaptation next.
Fig.~\ref{fig:feature-correspondence} visualizes the pre-task lattice $Z$ across four sensors using three fixed PressurePose reference tokens, illustrating shared feature organization alongside spatial-coordinate effects.

\subsection{Backbone Replacement and Adaptation}
Tab.~\ref{tab:supervised-hmr} tests modularity by dropping \method{} into released PressureNet and BodyMAP hosts under their original heads, splits, schedules, and evaluators. On PressurePose, frozen replacement already improves PressureNet and fine-tuning the upper four encoder blocks with the host head lowers errors further. On SLP, frozen replacement underfits because BodyMAP's new mesh head reads only a global feature without our spatial decoder (diagnostics in the supplement), whereas full tuning across both original phases surpasses the native backbone.

\begin{table}[!tb]
\centering
\small
\setlength{\tabcolsep}{2.0pt}
\begin{tabular*}{\columnwidth}{@{\extracolsep{\fill}}llrr@{}}
\toprule
Task and setting & Metric & Scratch & Pretr. \\
\midrule
TIP HMR (3000 upd.) & MPJPE (mm) $\downarrow$ & 69.09 & \textbf{57.86} \\
& PA-MPJPE (mm) $\downarrow$ & 54.62 & \textbf{44.88} \\
HLPP, 1\% (real.\ 1.56\%) & Macro-F1 (\%) $\uparrow$ & 81.23 & \textbf{93.66} \\
HLPP, 5\% (real.\ 4.69\%) & Macro-F1 (\%) $\uparrow$ & 95.36 & \textbf{98.11} \\
HLPP, 10\% (real.\ 9.38\%) & Macro-F1 (\%) $\uparrow$ & 96.71 & \textbf{98.58} \\
SLP waist (100 ep.) & MAE (cm) $\downarrow$ & 5.197 & \textbf{4.286} \\
& RMSE (cm) $\downarrow$ & 6.687 & \textbf{5.429} \\
\bottomrule
\end{tabular*}
\caption{Pretraining reuse (Scratch vs.\ Pretrained \method{}) under matched downstream budgets (TIP-excluded 959145-record parent; HLPP labels sampled within training folds; SLP waist excludes waist labels and test subjects from pretraining). Frozen-encoder waist result in supplement.}
\label{tab:reuse}
\end{table}

\begin{table}[!tb]
\centering
\small
\setlength{\tabcolsep}{1.5pt}
\begin{tabular*}{\columnwidth}{@{\extracolsep{\fill}}lrrrrr@{}}
\toprule
& \multicolumn{2}{c}{TIP (mm)} & Ctrl. & \multicolumn{2}{c}{Rot.\ $\Delta$ ($^\circ$)} \\
\cmidrule(lr){2-3}\cmidrule(l){5-6}
Input & MPJPE & PA & ACC & 0.5$\times$ & 2$\times$ \\
\midrule
Raw, resized & 58.72 & 45.33 & 25.710 & 3.201 & 5.867 \\
$\log(1+P)$ & 58.92 & 45.73 & 21.044 & -- & -- \\
Per-frame z-score & 57.43 & 44.24 & 22.249 & -- & -- \\
$q$ & 58.04 & 44.46 & 20.228 & 0.025 & 0.001 \\
$q$ + native load & 57.78 & 44.13 & 19.056 & 4.925 & 5.570 \\
$q,M$ & 57.60 & 44.58 & 19.156 & -- & -- \\
$q,\operatorname{rank}(q),M$ & 58.74 & 45.11 & 18.395 & -- & -- \\
$q,\operatorname{rank}(q),\ell,M$ & 58.44 & 45.26 & 19.727 & -- & -- \\
Six channels & 57.86 & 44.88 & 19.200 & 0.106 & 0.055 \\
\bottomrule
\end{tabular*}
\caption{Input controls on the TIP-excluded pool (959145 records; 61745 pretraining, 3000 HMR updates). TIP MPJPE/PA are frame-weighted; Ctrl.\ ACC is subject-equal (mm/frame$^2$); Rot.\ $\Delta$ is mean geodesic rotation change over 35739 frames and 24 joints under native gain. Native load adds broadcast $\log(1{+}\mathrm{mean}(P))$ and $\log(1{+}\mathrm{sum}(P))$.}
\label{tab:input}
\end{table}

\begin{table}[!tb]
\centering
\small
\setlength{\tabcolsep}{1.5pt}
\textbf{(a) Matched-capacity multi-task \& robustness}\\[2pt]
\begin{tabular*}{\columnwidth}{@{\extracolsep{\fill}}lrrrr@{}}
\toprule
Encoder & TIP PA & HLPP & PoPu & Ctrl.\ C/P ($\Delta$) \\
\midrule
Matched ViT & 42.32 & 99.53 & 55.04 & \textbf{147.6}/153.6 (+6.09) \\
\textbf{Full PSSF} & \textbf{41.97} & \textbf{99.61} & \textbf{55.49} & 151.2/153.1 (\textbf{+1.87}) \\
\bottomrule
\end{tabular*}\\[4pt]
\textbf{(b) Fixed-width PSSF ablations on TIP (mm $\downarrow$)}\\[2pt]
\begin{tabular*}{\columnwidth}{@{\extracolsep{\fill}}lrrrr@{}}
\toprule
Variant & MPJPE & rMPJPE & PA & MPVE \\
\midrule
Regular lattice only & 57.4 & 49.4 & 42.4 & 67.0 \\
Boundary guidance only & 57.1 & 49.2 & 42.5 & 66.9 \\
64 supports + 8 regions & 57.7 & 49.3 & 42.2 & 67.3 \\
96 supports + 24 regions & 57.8 & 49.4 & 42.2 & 67.3 \\
Uniform supports + regions & 57.4 & 49.5 & 42.3 & 67.1 \\
\textbf{Full PSSF} & \textbf{57.0} & \textbf{48.9} & \textbf{42.0} & \textbf{66.5} \\
\bottomrule
\end{tabular*}
\caption{Architecture controls on the 1001874-record pool (61745 pretraining, 3000-update HMR control vs.\ release specialist in Tab.~\ref{tab:controlled}). (a) Parameter-matched Full PSSF vs.\ ViT (6.24/5.09 GMAC): TIP PA-MPJPE (mm), HLPP Acc.\ (\%), PoPu mIoU (\%), and controlled clean/11-perturbation (C/P) PA-MPJPE ($\Delta$). (b) Fixed-width PSSF ablations (Full/regular-only: 6.24/4.91 GMAC). Equal-compute ViT and sweeps in supplement.}
\label{tab:architecture}
\end{table}

\paragraph{Initialization, low-label, and unseen transfer.}
Tab.~\ref{tab:reuse} isolates pretraining gains under matched downstream budgets. Initializing from a TIP-excluded parent markedly beats scratch training on TIP HMR, delivers the largest HLPP margin at 1\% labels (retaining gains at 5\% and 10\%), and transfers to an unseen target—regressing SLP waist circumference with a lightweight MLP head (excluding waist labels and test subjects from pretraining)—reducing both MAE and RMSE by over 17\% (frozen-encoder variant in supplement).

\subsection{Input Representation Controls}
Tab.~\ref{tab:input} ablates input channels using the TIP-excluded pool, with unused slots zeroed to fix capacity. Raw and log-scaled inputs suffer high jitter and severe sensitivity to multiplicative gain shifts, whereas quantile normalization ($q$) and validity ($M$) stabilize cross-array geometry. Although $z$-score and $q$ with native load slightly reduce clean TIP error, native load remains sensitive to gain changes. Relative to raw and native-load inputs, the full six-channel representation reduces gain-induced rotation drift by over an order of magnitude while maintaining competitive accuracy and stability alongside rank, local-contrast, and coordinate channels.

\subsection{Architecture, Compute and Robustness}
Tab.~\ref{tab:architecture}(a) compares Full PSSF with a parameter-matched ViT (MLP ratio 3.32) under identical data, sampling, objectives, and updates: Full PSSF wins across HMR, classification, and segmentation. Even an equal-compute ViT given extra updates to match registered pretraining FLOPs within $0.001\%$ (6.24 vs.\ 5.09 GMAC) still trails on TIP PA-MPJPE (42.07\,mm) and generalizes poorly to the controlled benchmark (171.7\,mm clean; full metrics in the supplement).

\paragraph{Support fusion components.}
Tab.~\ref{tab:architecture}(b) dissects PSSF at fixed width: removing sparse supports (regular lattice only), dropping load salience (boundary-only or uniform supports), or altering the support-to-region budget degrades all four geometric metrics, confirming that load-and-boundary guidance preserves sparse pressure cues (see supplement).

\paragraph{Native-space robustness.}
We stress-test both encoders on the held-out controlled benchmark under 11 unseen native-space perturbations (gains, response powers, noise, dead taxels/rows/columns, saturation, and $2\times$ downsampling). As shown in Tab.~\ref{tab:architecture}(a), although matched ViT has slightly lower clean error here, its error degrades over $3\times$ as severely under perturbations, whereas Full PSSF remains highly stable.

\subsection{Pretraining Objectives}
\begin{table}[!htb]
\centering
\small
\setlength{\tabcolsep}{0.8pt}
\begin{tabular}{@{}L{0.29\linewidth}*{3}{C{0.07\linewidth}}*{3}{C{0.15\linewidth}}@{}}
\toprule
& \multicolumn{3}{c}{\shortstack{\textbf{Pretraining}\\\textbf{objective}}} &
\multicolumn{3}{c}{\shortstack{\textbf{Downstream}\\\textbf{probe}}} \\
\cmidrule(lr){2-4}\cmidrule(l){5-7}
\textbf{Variant} & M & C+B & S &
\shortstack{HLPP\\F1} &
\shortstack{PoPu\\mIoU} &
\shortstack{TIP\\rMPJPE} \\
\midrule
Scratch & & & & 84.8 & 54.2 & 421.6 \\
Matched P-MAE & $\checkmark$ & & & 85.3 & 53.4 & 271.4 \\
Full $-$ Semantic & $\checkmark$ & $\checkmark$ & & 95.4 & \textbf{54.9} & 268.6 \\
\textbf{\method{} (full)} & $\checkmark$ & $\checkmark$ & $\checkmark$ & \textbf{98.7} & \textbf{54.9} & \textbf{260.8} \\
\bottomrule
\end{tabular}
\caption{Pretraining-objective ablation. M: masked recovery; C+B: consistency and support balancing; S: semantic alignment. TIP rMPJPE is in mm.}
\label{tab:ablation}
\end{table}

Tab.~\ref{tab:ablation} ablates the three pretraining objective groups via frozen-encoder probes selected on validation data. Masked pressure recovery provides the primary geometric foundation over scratch initialization; consistency and support balancing strengthen classification and dense segmentation; and annotation-routed semantic alignment delivers the final posture gain with one shared checkpoint.

\section{Limitations and Future Work}
Pressure captures contact load rather than full 3D geometry: noncontact limbs are weakly observed, contact area shifts with compliance and body shape, and distinct poses can yield similar maps, while source-only transfer remains sensitive to sensor-layout and projected-to-real mask shifts. Future work will adapt sensor tokens from UniTouch~\citep{yang2024unitouch} for cross-sensor transfer, add temporal pretraining objectives, and expand mattress types and longitudinal evaluation.

\section{Conclusion}
We introduce \method{}, an in-bed pressure foundation model that learns reusable global-spatial representations from heterogeneous pressure datasets through pressure-native encoding, PSSF, and annotation-routed multi-source pretraining. Integrated with pressure-native canonicalization and task-specific interfaces in \framework{}, the learned representations support posture classification, body-part segmentation, and HMR. Experiments further demonstrate transfer to an unseen downstream task of waist circumference regression, effective source-only and low-label transfer, and robustness to variations in sensor gain, mattress support conditions, and sensor degradation. More broadly, pairing physics-guided canonicalization and sparse support fusion with annotation-routed pretraining offers a scalable blueprint for unified Physical AI representations.

\section*{Acknowledgments}
This work was supported in part by the NSFC (No.62422110 and No.82441013), the National Key R\&D Program of China (No.2024YFB2809101), the Tsinghua University-Sleemon Joint Research Center for Intelligent Sleep (JCIS) under Project No. 20252910003, the fellowship of China National Postdoctoral Program for Innovative Talents (BX20250399), the Shuimu Tsinghua Scholar Program.
\bibliography{references}

\end{document}